\documentclass[sigconf,nonacm]{acmart}
\usepackage{booktabs,tabularx,array,microtype,enumitem}
\graphicspath{{figures/}}
\setcopyright{none}
\acmDOI{}
\acmISBN{}
\newcommand{\simple}{\emph{Simple}}
\newcommand{\detailed}{\emph{Detailed}}
\newcommand{\none}{\emph{None}}

\begin{document}
\title[A Framing Problem]{A Framing Problem: How Reliably Can Vision-Language Models Describe Cinematic Shot Size?}
\subtitle{Technical Report}
\author{David Ledo}
\email{david.ledo@autodesk.com}
\affiliation{\institution{Autodesk Research}\city{Toronto}\state{Ontario}\country{Canada}}
\author{Frederik Brudy}
\email{frederik.brudy@autodesk.com}
\affiliation{\institution{Autodesk Research}\city{Toronto}\state{Ontario}\country{Canada}}
\renewcommand{\shortauthors}{Ledo and Brudy}

\begin{abstract}
Cinematography offers a rich vocabulary for describing images, including frame size and camera angle. Generative image tools, however, do not always follow these instructions. Vision-language models (VLMs) are relevant to this problem through automated training captions and, in some generators, text conditioning. To examine their cinematic classification capabilities, we compare 24 VLMs against seven-category reference labels for 990 ShotDeck stills, alongside focused label-order and repeated-call studies. The highest observed exact agreement is 70.5\%, rising to 96.8\% when neighboring categories are accepted. Reversing label order changes up to 34.3\% of predictions in the two models tested. Across two repetition batches covering seven commercial models and three image identifiers, mean modal agreement exceeds 80\% for every model, but individual image--prompt--effort combinations range from 50\% to 100\%. Consistency does not guarantee agreement with the reference. We discuss implications for cinematic tagging and prompt assistance, including subject selection and uncertainty in the reference labels. These classification results motivate validation for intended uses; they do not establish that VLM errors cause generation failures.
\end{abstract}

\begin{teaserfigure}
\includegraphics[width=\textwidth]{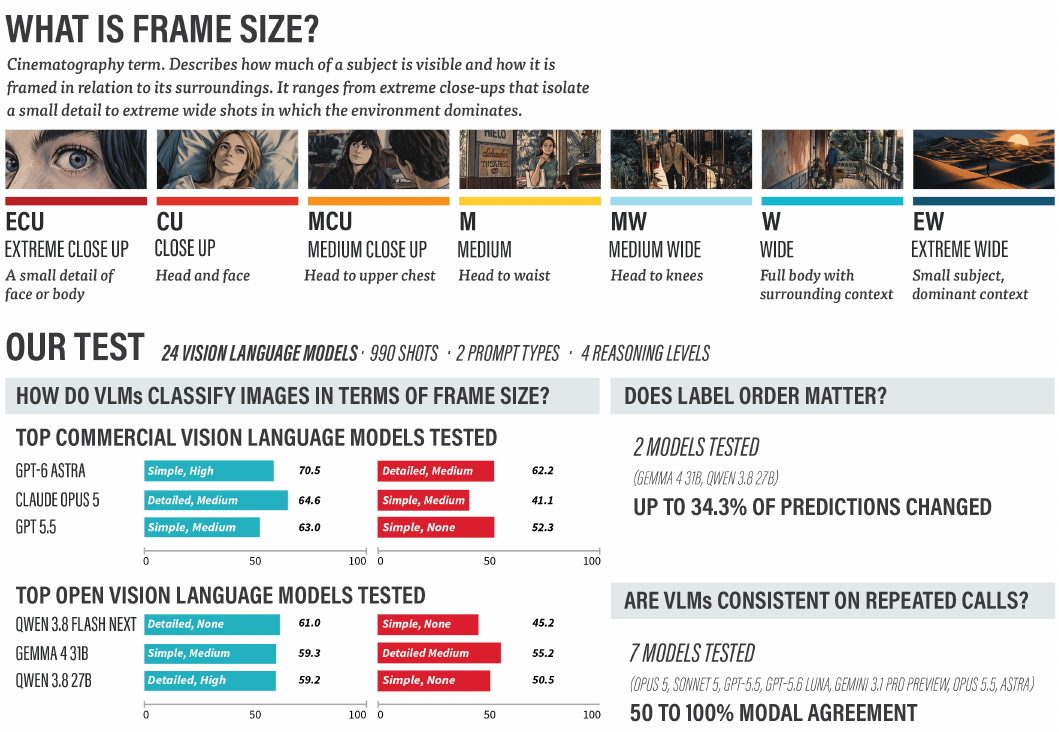}
\caption{Shot-size vocabulary and study overview. The seven generated illustrations introduce the categories; they were not evaluated inputs. The main comparison covers 24 VLMs and 990 original ShotDeck stills, with two prompts and available reasoning settings. Teal and red bars summarize the best and worst tested configurations of selected leading models, measured by exact reference agreement (percent). Reversing label order changes up to 34.3\% of predictions in two models. A separate study of seven commercial models and three image identifiers finds 50--100\% modal agreement across fixed image--prompt--effort configurations: the share of valid responses taking the most frequent label. Repeatability does not establish reference agreement.}
\Description{Seven generated illustrations show extreme close-up, close-up, medium close-up, medium, medium wide, wide, and extreme wide, with a red-to-blue category key. Below, selected commercial and open models are compared by their best and worst exact reference agreement. The highest score is 70.5 percent. Separate panels report up to 34.3 percent changed predictions under label-order reversal in two models and 50 to 100 percent modal agreement across repeated-call configurations in seven commercial models.}
\label{fig:overview}
\end{teaserfigure}
\maketitle

\section{Introduction}
One common challenge when working with generative AI for image and video is controllability. No matter how specific a prompt becomes, some elements remain open to interpretation and may reflect aspects of a model's training data and training process. Even when a prompt explicitly specifies a visual element, the generated result may not follow that instruction consistently.

There are many ways to guide an output, such as fine-tuning with low-rank adapters (LoRAs) \cite{hu2022lora} or using images as structural guidance (e.g., ControlNet \cite{zhang2023controlnet}). Terminology used in film offers another way to describe a visual more precisely. For example, \textit{frame size}, also called \textit{shot size}, refers to how much of a main subject is visible in a frame in relation to the surrounding context. A \textit{close-up} typically shows the subject's head; a \textit{medium shot} shows approximately the head to the waist. Additional conventions describe the vertical camera angle (e.g., \textit{high-angle}, \textit{low-angle}), special kinds of shots (e.g., \textit{over-the-shoulder}), colour palettes, mood, and lighting. For filmmakers, this vocabulary adds precision and supports visual storytelling. A close-up can direct attention to a reaction, while a wider shot can establish a relationship between a person and a place \cite{bordwell2020film,katz2019film,mercado2022filmmaker}. Rather than asking only that an image look ``cinematic,'' a creator can describe how it should be composed to reflect their \textit{cinematic intent}.

Official image and video prompting guides recommend cinematic descriptions, including framing and camera angles \cite{googleVideoPromptGuide,runwayGen4ImagePromptGuide}. Such guidance does not guarantee consistent execution: Google's video guide, for example, cautions that advanced camera angles can have varying reliability \cite{googleVideoPromptGuide}. Our own frustrations generating hundreds of thousands of images and training LoRAs without consistently realizing these descriptions motivated us to examine vision-language models' (VLMs') ability to interpret cinematic terms. VLMs are relevant because models can produce training captions, and some generators use a multimodal model in their text-conditioning pipeline \cite{betker2023dalle3,wu2025qwenimage}. Inconsistent cinematic interpretation might relate to non-expert captioning, general-purpose training, or erroneous descriptions, but these remain hypotheses. The present study evaluates frame-size classification; it does not establish whether VLM errors cause failures to follow cinematic instructions during generation.

This article documents our ongoing work to evaluate VLMs' ability to identify cinematic attributes in an image, thus far covering seven frame sizes: extreme close-up, close-up, medium close-up, medium, medium wide, wide, and extreme wide. We compare VLM responses to 990 images from ShotDeck, a repository of cinematic imagery with metadata labels. These labels provide a starting point for comparison, although we have not formally validated the full cohort with experts, do not know how much experts would agree when labeling it, and recognize that some images may be ambiguous. We examine supported reasoning levels and two prompts: \simple{} and \detailed{} (the latter supplies a rubric). Our tests address three questions:

\begin{enumerate}[leftmargin=*,itemsep=3pt]
\item \textbf{How closely do VLM frame-size classifications agree with the reference across different images?} We compare 24 VLMs under available prompt and reasoning configurations. GPT-6 Astra with \simple{} at High effort yields the highest observed exact agreement, 70.5\%, against the ShotDeck reference.
\item \textbf{To what extent does label order affect VLM classification?} In a focused comparison of Qwen~3.8~27B and Gemma~4~31B, reversing the available labels changes up to 34.3\% of classifications while preserving the categories and other settings.
\item \textbf{How consistent are VLM classifications across repeated calls?} Two focused batches cover seven commercial models and three image identifiers, using ten repetitions per configuration for the original five models and thirty for two additional models. Every model's mean modal agreement exceeds 80\%, but individual image--prompt--effort combinations range from 50\% to 100\%. Seeds are controlled only where supported by the recorded requests.
\end{enumerate}

Overall, we highlight two takeaways: VLM captioning, prompt enhancement, and analytics based on cinematic language need validation for their intended use; and making cinematic vocabulary effective for image and video generation requires further work on how models and people interpret these descriptions.

\section{Background and Related Work}
Our question connects a filmmaking convention with its use in computational tools. We first explain what shot size describes and how prior work has approached its recognition. We then consider why cinematic language matters for creative control, before addressing two issues that shape our evaluation: sensitivity to the instruction and disagreement about the reference label.

\subsection{Shot Size as a Cinematic Description}
Shot size describes the scale at which a subject is presented. Common teaching examples refer to a person: a close-up emphasizes the face, a medium shot shows approximately the upper half of the body, and a wide shot includes the full person and their surroundings \cite{bowen2018grammar,mercado2022filmmaker}. These examples provide useful reference points, but an image may contain several people, an isolated body part, or no person at all. The framing also interacts with staging and the viewer's attention. A seven-category label therefore compresses a richer description of a scene.

Computer vision research has addressed shot-scale recognition through dedicated datasets and classifiers. MovieNet includes shot-level information within a broader account of movie content \cite{huang2020movienet}. Rao et al.'s Subject Guidance Network separates subject and background information for classifying shot scale and movement \cite{rao2020unified}. CineScale provides frame-level annotations for studying cinematic shot scale \cite{savardi2021cinescale}. These approaches establish shot size as a computationally useful attribute, while also showing that subject information and annotation conventions are part of the task.

More recently, ShotBench evaluates VLMs across eight dimensions of cinematic understanding, using questions annotated by trained annotators or curated from professional cinematography resources \cite{liu2025shotbench}. Its results identify difficulties with cinematic interpretation beyond general image recognition. CameraBench addresses camera motion in video \cite{lin2025camerabench}, while CHAI develops precise video language through human--AI oversight \cite{lin2026chai}. Our evaluation is narrower: we keep the image cohort and seven-label task fixed to examine how shot-size predictions respond to different instructions and inference settings. We do not compare scores directly across these benchmarks, whose inputs, tasks, and annotation processes differ.

\subsection{Language and Control in Creative Tools}
Research in HCI has examined how people formulate and refine prompts for visual generation \cite{liu2022design,wang2024promptcharm}. Systems such as Paratrouper and Protosampling place generation within an iterative creative activity, where people explore alternatives and carry visual material forward \cite{leong2025paratrouper,guo2026protosampling}. Generative Rotoscoping similarly describes the practical work involved in using generative video-to-video processes \cite{ledo2025rotoscoping}. These perspectives motivate our interest in control as something a person needs to use repeatedly while developing an idea.

Language is only one possible input. ControlNet uses additional spatial conditions, such as edges or pose, to guide image generation \cite{zhang2023controlnet}. CameraCtrl provides camera control for video diffusion models \cite{he2025cameractrl}. Such methods suggest ways to make a request more explicit, but they also require information beyond a shot-size word. For a creator who already knows how to describe a shot, it remains attractive to express that intention directly in language. Our concern is what happens when tools interpret, expand, or evaluate that language on the creator's behalf.

The relation between understanding and generation also depends on architecture. Qwen-Image, for example, uses a frozen Qwen2.5-VL model in its text-conditioning process \cite{wu2025qwenimage}. DALL-E~3 investigates improving generation through more descriptive captions \cite{betker2023dalle3}. These are concrete reasons to study the quality of image descriptions. They do not establish that every generator uses a VLM encoder, or that an incorrect classification response identifies the cause of a generation failure.

\subsection{Sensitivity and Disagreement}
Prompt design introduces another source of uncertainty. Sclar et al. show that language-model performance can depend on seemingly incidental formatting choices \cite{sclar2024quantifying}, and Pezeshkpour and Hruschka examine sensitivity to the order of multiple-choice options \cite{pezeshkpour2024large}. We examine a related issue for cinematic classification: does rearranging an ordered vocabulary change how the same image is labeled?

Uncertainty also exists in the reference labels. Work on human label variation cautions against treating every disagreement as an annotation mistake \cite{plank2022human,uma2021learning}. Jury Learning makes differing human perspectives explicit in a learning system \cite{gordon2022jury}. For shot size, disagreement might reflect an error, a boundary convention, or attention to different subjects. We cannot distinguish these explanations from a reference label and a model response alone. This is why our analysis includes both numerical agreement and inspection of the images that those numbers summarize.

\section{Methods}
To examine how reliably models apply shot-size terms, we asked each model to assign one of seven labels to a film still. We varied whether the prompt supplied definitions, how much reasoning the model was asked to perform, and, in a separate comparison, the order of the categories. The images and reference labels remained fixed. We describe the reference cohort and complete instructions first, then explain the inference settings, scoring, and visual inspection used to interpret the responses.

\subsection{Images and Reference Labels}
We drew the images from a local ShotDeck\footnote{\url{https://shotdeck.com/}} snapshot. The sampling procedure selected stills with one canonical shot-size label and an available image file, balancing the seven categories and distributing selection across production titles by round-robin sampling within each category. The initial sample contained 1,000 stills. On August~19, 2026, reference metadata was resynchronized from \texttt{shotdeck-0826.db}: 16 stills received changed labels and ten were excluded, leaving 990 in the shared cohort. Some changes crossed several categories; this reconciliation should not be confused with ordinary adjacent-category disagreement. We use the corrected labels from Frame Analyst's consolidated database to rescore all responses, including commercial responses whose original evaluation files retain older correctness fields. The ten exclusions remain identifiable in the source records. This metadata correction was not an independent expert validation of the resulting reference.

The resulting cohort covers 558 production titles. Its category counts, from extreme close-up to extreme wide, are 142, 143, 141, 142, 141, 140, and 141. Figure~\ref{fig:overview} illustrates the vocabulary with generated reinterpretations of selected cohort images; these illustrations are not evaluated inputs. Balancing gives each category a similar influence on the reported agreement. It does not estimate how often these shot sizes occur in cinema or in ShotDeck as a whole. Selection across titles reduces concentration within a single production, but does not make all stills independent or remove similarities between them.

We refer to ShotDeck's tags as \emph{reference labels}. A library organized for cinematic reference is a useful place to begin, but we do not know who assigned each tag, whether multiple people reviewed it, or which definitions they used. Informal discussion with a cinematographer also led us to question some tags. This was not a systematic annotation study, and we have not replaced the reference with our own judgments. Keeping the original labels allows us to report the comparison transparently while examining where it becomes difficult to interpret.

Restricting the sample to single-label stills makes a one-label comparison possible, but it also narrows the study. Images carrying multiple ShotDeck labels may be especially relevant to the ambiguity we discuss later. Their exclusion should not be read as evidence that the remaining images have only one reasonable interpretation.

\subsection{The Two Prompts}
Table~\ref{tab:prompts} gives the prompts used in the main comparison. We call them \simple{} and \detailed{} to match Frame Analyst; the stored condition names are \texttt{bare} and \texttt{rubric}. Both ask for one label and supply the same seven options. Neither includes labeled examples or demonstrations.

The \simple{} prompt asks for the frame size and leaves the model to interpret the terms. The \detailed{} prompt supplies descriptions based primarily on human subjects, then asks the model to extend the same progression to non-human subjects. It also explicitly names the \emph{primary subject}, which the \simple{} prompt does not. This comparison consequently tests two complete instructions, not the isolated effect of adding definitions. Differences can arise from the definitions, the subject instruction, their additional length, or their interaction.

We include these details because they are part of the question we are asking. A more elaborate prompt can make a convention explicit, but it also selects that convention for the model. In particular, the description of a close-up in Table~\ref{tab:prompts} emphasizes a head filling most of the frame. We do not assume this formulation captures every cinematic use of the term. It is an instruction being evaluated, not a settled account of cinematographic practice.

\begin{table*}[t]
\caption{The complete prompt wording. In the label-order comparison, the seven options are listed from extreme wide to extreme close up; the Detailed prompt's definition lines are reversed as well. Other wording is retained.}
\label{tab:prompts}
\small
\begin{tabularx}{\textwidth}{@{}X@{}}
\toprule
\textbf{Simple}\par
What is the frame size of this image? Respond only with the most appropriate approximation: ``extreme close up'', ``close up'', ``medium close up'', ``medium'', ``medium wide'', ``wide'', ``extreme wide''.\\
\midrule
\textbf{Detailed}\par
Determine the framing size of the primary subject. Classify the framing according to how much of the primary subject is visible, how large it is within the frame, and how much surrounding context is visible.\par\smallskip
For people, use these conventions:\par\smallskip
``extreme close up'' --- only a small part of the face or body is visible (e.g., eyes, mouth, or part of the face).\par
``close up'' --- the head/face fills most of the frame, with little surrounding space.\par
``medium close up'' --- the head and shoulders/upper chest are visible.\par
``medium'' --- approximately waist-up.\par
``medium wide'' --- approximately knee-up or mid-thigh-up.\par
``wide'' --- the full person is visible, with meaningful surrounding environment, while the person remains a prominent subject.\par
``extreme wide'' --- the person is small relative to the frame and the environment dominates.\par\smallskip
For non-human subjects, use the same progression based on the proportion of the primary subject visible, its size within the frame, and the amount of surrounding context.\par\smallskip
If the framing falls between categories, choose the closest category.\par\smallskip
Respond with exactly one of: ``extreme close up'', ``close up'', ``medium close up'', ``medium'', ``medium wide'', ``wide'', ``extreme wide''.\\
\bottomrule
\end{tabularx}
\end{table*}

\subsection{Models and Inference Settings}
The evaluation contains 17 locally hosted open-weight models and seven commercial models accessed through vision APIs, with recorded responses from August~11 to November~13, 2026. Figure~\ref{fig:agreement} names all 24 models. We retain the names recorded in the evaluation, including local variants, rather than treating them as interchangeable representatives of an entire model family. Sixteen local models ran through Ollama using Q4\_K\_M quantization; Qwen~3.8 Flash Next~125B ran through llama.cpp at Q8\_0. Quantization reduces the precision used to store model weights and is part of the configuration evaluated here.

The local collection used greedy settings: temperature~0, \texttt{top\_k=1}, and recorded seed~12345. Each request paired an image with one prompt, without a preceding conversation. The local runner submitted the source image file; image processing within the model backend was not standardized across architectures. The commercial arm used images resized to a 1,536-pixel long edge. The unified response table does not retain per-call seeds, reasoning traces, or token counts; some original commercial request records do contain seed settings. We therefore do not claim identical sampling or image preprocessing across local and commercial systems.

We organize the requested reasoning settings as \none{}, Low, Medium, and High, but these names are a reporting convenience. They are not common amounts of computation. Table~\ref{tab:settings} summarizes the relevant differences. In particular, a request to disable thinking did not prevent every local model from emitting reasoning, and some settings changed output or context limits as well as the requested effort. The results describe these available configurations rather than isolating a universal effect of ``more thinking.''

Both prompts were evaluated at \none{} for 23 models; Claude Opus~5.5 instead uses adaptive Low as its lowest setting. Medium was also evaluated for the 14 local models with collected reasoning conditions; Gemma~3~12B, Mistral Small~3.2~24B, and Qwen~2.5~VL~7B have only the two \none{} conditions. Qwen~3.8~27B additionally has Low and High conditions. Each commercial model has three effort settings for both prompts: \none{}, Medium, and High, except Opus~5.5's Low, Medium, and High. This produces 108 model--prompt--effort combinations and 106,847 recorded responses out of 106,920 possible image--condition pairs. The 73 missing responses are retained as failures to provide an answer.

\begin{table*}[t]
\caption{Requested inference settings. The effort names group different backend controls; they should not be interpreted as equal reasoning budgets. Output limits can also affect whether a model reaches a final label.}
\label{tab:settings}
\small
\begin{tabularx}{\textwidth}{@{}p{1.38in}X X@{}}
\toprule
\textbf{Collection} & \textbf{Requested effort} & \textbf{Recorded limits and relevant differences}\\
\midrule
Ollama local models & None: \texttt{think=false}. Medium: \texttt{think=true} where collected. & 8,192-token context; output cap 3,584 for None and 4,096 for Medium. A disabled-thinking request was not honored by every model.\\[3pt]
Qwen 3.8 27B, extra conditions & Low: \texttt{think="low"}. High: \texttt{think="high"}. & Both use a 16,384-token context and 11,264-token output cap, unlike this model's None and Medium conditions.\\[3pt]
Qwen 125B via llama.cpp & None, Medium & 24,576-token context. None uses a 3,584-token output cap. Medium allows 12,288 reasoning tokens plus 2,048 answer tokens.\\[3pt]
Commercial APIs & None (Low for Opus~5.5), Medium, High & Gemini: budgets 0, 8,192, 32,768. OpenAI: categorical None, Medium, High. Claude: disabled or adaptive Low at the lowest setting, adaptive Medium/Max for the higher settings. These controls are not equivalent.\\
\bottomrule
\end{tabularx}
\end{table*}

\subsection{Reversing the Label Order}
For Qwen~3.8~27B and Gemma~4~31B, we repeated both prompts at \none{} and Medium with the categories listed from widest to tightest. In the \detailed{} prompt, we reversed both the definition lines and the final option list. This arm contains 7,920 additional responses: two models, two prompts, two settings, and 990 stills. Each response is paired with its forward-order counterpart for the same image.

The reversal preserves the available categories and their descriptions. It allows us to ask whether their presentation order changes the selected label. This is a sensitivity comparison under greedy local settings, not a repeated-sampling study. We did not collect repeated identical requests for these two local models. The separate commercial repetition study below cannot serve as a direct baseline for their label-order changes.

\subsection{Repeated Calls Under Fixed Instructions}
We analyze two three-image batches in the stability database. The September~14 batch contains five commercial models (Opus~5, Sonnet~5, GPT-5.5, GPT-5.6 Luna, and Gemini~3.1 Pro Preview), with ten calls for every image--prompt--effort combination. The November~13 extension adds Opus~5.5 and GPT-6 Astra with thirty calls per combination. Each model has three images, two prompts, and three effort settings, producing 18 cells per model. The batches contain 900 and 1,080 calls respectively: 1,980 calls across 126 cells. Earlier pilot experiments, including an additional image, are not pooled with these batches.

The three input identifiers are \texttt{86AH82E2}, \texttt{GFVCSSQ8}, and \texttt{9TGCJ0WZ}, with stored references close-up, extreme wide, and medium. Their labels match the corrected benchmark reference; the August reconciliation therefore does not change their scores. Figure~\ref{fig:consistency} displays generated illustrations of the current local photos matching these IDs; the illustrations were not evaluated. The local originals are byte-identical to the local test-image copies. The repetition database's production-title metadata differs from the current catalogue and input hashes were not retained, so the historical API inputs cannot be independently verified at the file level.

Within each cell, the stored prompt is identical. The records mark seed control for Gemini and OpenAI requests, but not Claude requests. We therefore describe repeated-call consistency, not a uniform causal effect of changing seeds. Requested effort follows the same reporting convention as the main comparison, including Opus~5.5's adaptive Low setting.

We define \emph{modal agreement} as the number of valid responses taking the most frequent label divided by the number of valid responses in that fixed model--image--prompt--effort cell. A tied mode uses the tied maximum count. Each model's mean is the unweighted mean of its 18 cell percentages. This measures repeatability, not agreement with ShotDeck. Two error responses in the first batch and eleven empty responses in the extension leave 1,967 valid labels. We retain their counts and also report an all-scheduled-calls sensitivity analysis, where missing labels contribute no modal agreement. Different repetition counts and the small, purposively selected input set limit comparisons across models and batches.

\subsection{Reading the Responses}
The response parser maps a returned answer to the seven categories, allowing capitalization, punctuation, abbreviations, and some synonyms. It also separates available reasoning text from the final answer. Most responses are canonical labels; 354 are marked as extracted and 849 as ambiguous. The latter can still receive a label: when several categories appear, the parser selects the last one mentioned. We score the stored normalized label, rather than accepting or rejecting a response by its status flag. Some inherited synonym mappings are debatable: for example, ``aerial'' maps to extreme wide and ``insert'' to extreme close-up, although these terms can describe other aspects of a shot.

We retain this parser for comparability. As a sensitivity check, accepting only canonical responses leaves the strongest commercial condition unchanged and reduces the same selected local condition from 61.0\% to 59.6\%. This check does not validate the individual mappings, but makes their possible contribution to the reported performance more visible.

Our primary measure is \emph{exact agreement}: the proportion of the 990 stills for which a model returns the reference label. \emph{Within-one-category agreement} also counts the immediately neighboring categories, reflecting the ordered progression from tighter to wider framing. Invalid and missing responses receive no credit in either measure. We report answer coverage when it helps explain a difference between conditions. A changed prediction includes a change to or from an invalid answer; an invalid-to-invalid response remains unchanged at this level of analysis.

\begin{figure*}[!tp]
\includegraphics[width=\textwidth]{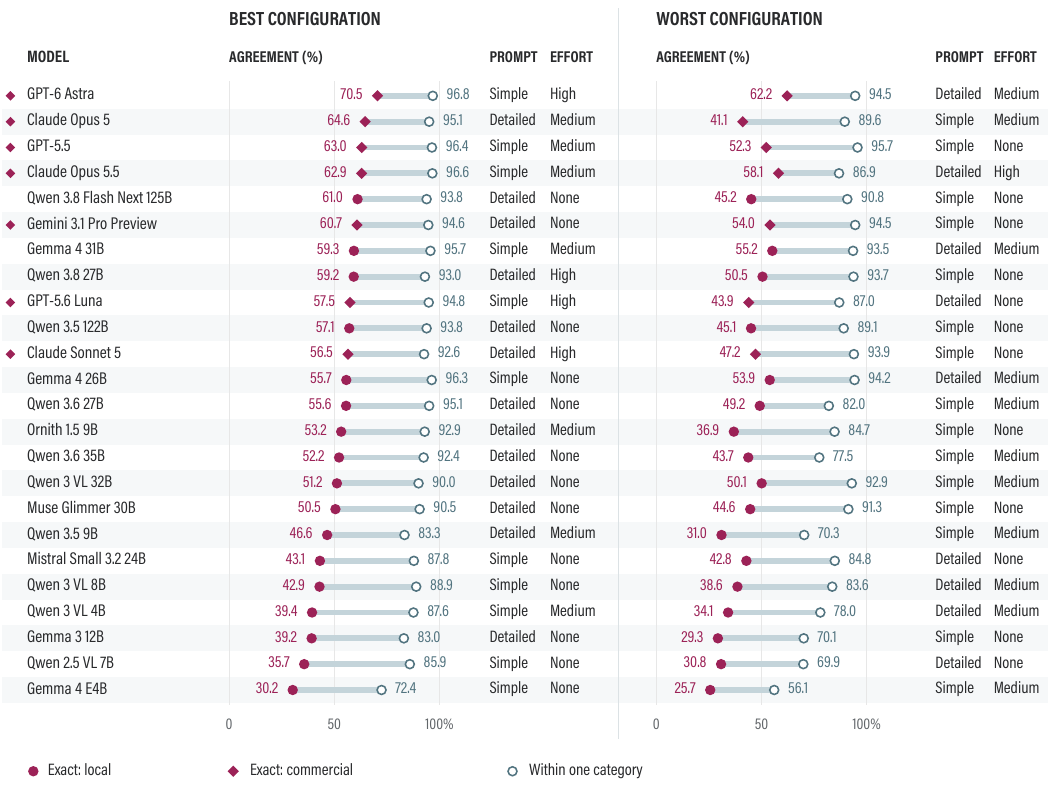}
\caption{Each model's best (left) and worst (right) tested configurations, selected by exact agreement on the same cohort. Filled circles identify local models and diamonds identify commercial models; open circles include neighboring categories from that same configuration. Rows align across panels, with separate prompt and effort columns. The number of tested conditions differs by model. Every denominator is 990, including invalid and missing responses, so a low score can also reflect incomplete answers. These are descriptive extrema, not held-out performance estimates.}
\Description{Two aligned panels show the best and worst tested conditions for 24 models. Best-condition exact agreement ranges from 30.2 to 70.5 percent. Each score and within-one-category score is labeled numerically; prompt and effort appear in separate columns.}
\label{fig:agreement}
\end{figure*}

To summarize the models, we select each model's highest exact-agreement condition on this cohort, breaking ties using the lowest mean class-wise false-positive rate, as in Frame Analyst. Figure~\ref{fig:agreement} also shows each model's lowest exact-agreement condition, with the highest false-positive rate breaking ties. Within-one-category scores come from those same configurations; they are not selected independently. This is an optimistic descriptive summary: selection and scoring use the same images, and models were tested under different numbers of conditions. It is not a held-out comparison of general performance. The pooled confusion view gives one selected prediction per model per image; prompt comparisons instead hold requested effort fixed. We use paired counts to show what changed, without treating the 106,847 main-comparison responses as independent examples or making population-level significance claims.

\subsection{Frame Analyst as a Working Artifact}
We developed Frame Analyst to inspect the evaluation while asking questions of it. The interface connects agreement summaries, distributions, confusion matrices, and flows between predictions to a still-level inspector. Selecting a group of marks makes it possible to look at the images behind an apparent pattern. The same shot-size colors follow a still through different classifications, so a changed distribution can be read in relation to the reference labels.

\begin{figure*}[!tp]
\includegraphics[width=\textwidth]{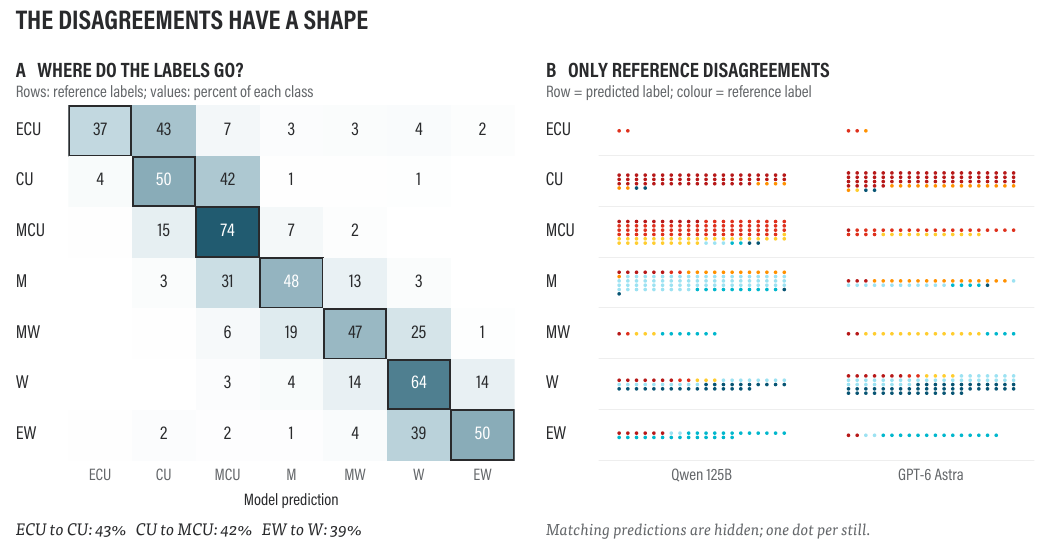}
\caption{Two views adapted from Frame Analyst. (A) Row-normalized confusion across one selected condition per model (23,760 possible predictions); outlined cells are exact matches. (B) Only valid predictions that disagree with the reference are shown. Each dot represents one still, colored by its reference category and grouped by its predicted category; matching predictions are hidden. Qwen~125B uses Detailed/None and GPT-6 Astra uses Simple/High. Dot positions within a row are for packing, not spatial measurements. Invalid and missing predictions are omitted from this display; panel A retains the full reference-class denominators.}
\Description{A confusion matrix shows strong neighboring-category disagreement. Beside it, two columns of colored dots show only reference disagreements for Qwen 125B and GPT-6 Astra. Rows indicate predicted categories and colors indicate reference categories.}
\label{fig:patterns}
\end{figure*}

\begin{figure*}[!tp]
\includegraphics[width=\textwidth]{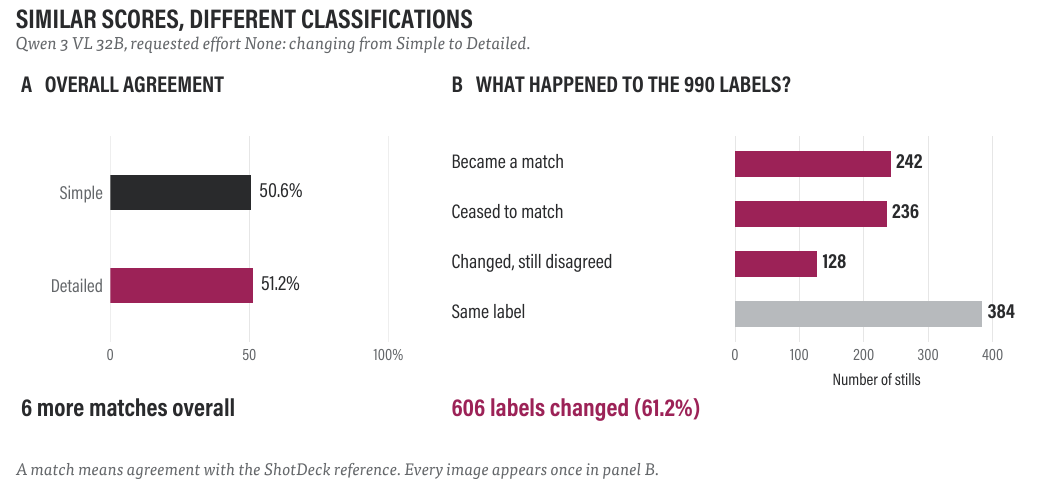}
\caption{Changing the prompt for Qwen~3~VL~32B at requested effort None. (A) Overall agreement changes little. (B) Of the 990 predictions, 242 become reference matches, 236 cease to match, and 128 change while still disagreeing; 384 keep the same label. Thus, six additional matches conceal 606 changed predictions. Magenta marks changed labels and grey marks unchanged labels in panel B. Both charts start at zero.}
\Description{Two horizontal bar charts. The first compares Simple agreement at 50.6 percent with Detailed agreement at 51.2 percent on a zero-to-100-percent axis. The second shows 242 gained matches, 236 lost matches, 128 changed non-matches, and 384 unchanged labels, with counts measured from zero.}
\label{fig:promptchanges}
\end{figure*}

This connection matters for our analysis. A lower score might reflect many neighboring disagreements, a tendency to favor one category, or a small set of unusual scenes. A matrix alone cannot show whether a disputed image contains a hand, a miniature, or two subjects at different scales. Frame Analyst let us move between those levels of description and identify cases for closer inspection. Figure~\ref{fig:patterns} adapts its dot distributions and confusion view for the report; Figure~\ref{fig:promptchanges} summarizes the changes between two prompt conditions. We present the artifact as part of our research process; we have not evaluated its usability or effectiveness with participants.

\begin{figure*}[!tp]
\includegraphics[width=\textwidth]{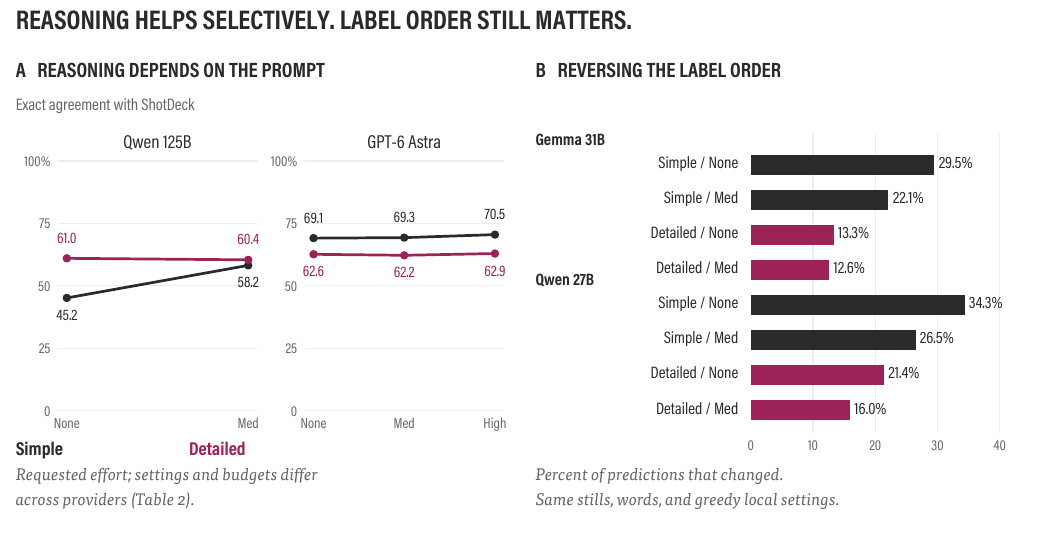}
\caption{(A) Exact agreement under different requested reasoning settings for two models, shown separately for Simple and Detailed prompts. The backend controls and token limits differ (Table~\ref{tab:settings}). (B) The percentage of predictions changed by reversing category order for the two local models tested. This compares different prompt presentations, not repeated identical requests.}
\Description{Two line plots show different reasoning effects for Simple and Detailed prompts. Eight horizontal bars show label-order changes between 12.6 and 34.3 percent, with larger changes under Simple prompts.}
\label{fig:effort}
\end{figure*}

\begin{figure*}[!tp]
\includegraphics[width=\textwidth]{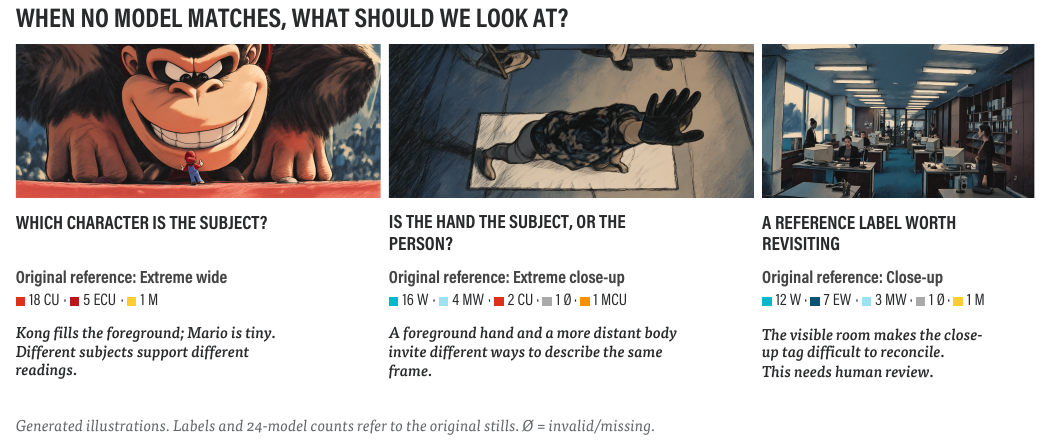}
\caption{Generated reinterpretations of three of the 30 benchmark stills where no best-condition prediction matches the reference. Labels and counts refer to the original ShotDeck stills, not these illustrations. Counts use one prediction per model from the best conditions in Figure~\ref{fig:agreement}; $\varnothing$ denotes invalid or missing answers. Colour swatches beside vote counts identify shot-size categories using the Figure~\ref{fig:overview} palette. Annotations summarize possible readings of the originals for review with cinematographers, without establishing model attention, expert consensus, or confirmed reference errors.}
\Description{Three generated illustrations with reference labels and model counts for the original benchmark stills. A large Kong and tiny Mario suggest competing subjects; a hand and a body suggest competing scales; an office scene illustrates the case with a disputed close-up tag. The models were not evaluated on these illustrations.}
\label{fig:cases}
\end{figure*}

\section{Results}
We first establish how closely the models reproduce the reference labels and where their disagreements occur. We then examine whether the predictions remain stable when the prompt, reasoning setting, or label order changes. We then return to individual stills to consider what an aggregate disagreement can leave unexplained, before examining consistency under repeated calls.

\subsection{Models Often Get Close, but Exact Labels Remain Difficult}
Figure~\ref{fig:agreement} shows each model's strongest and weakest observed conditions. GPT-6 Astra reaches 70.5\% exact agreement (698/990) with \simple{} at High effort. Claude Opus~5 reaches 64.6\%, GPT-5.5 reaches 63.0\%, and the added Opus~5.5 reaches 62.9\%. The strongest local result remains Qwen~3.8 Flash Next~125B at 61.0\%. Several smaller local models also approach 60\%. These observations make local models worth considering for this task, although the different configurations and selection procedure do not support a claim of equivalent performance.

The practical limitation is easier to see by considering what remains: even the highest-scoring condition differs from the reference on 292 of 990 stills (29.5\%). This is well above a uniform seven-way guess, whose expected agreement is approximately 14.3\%. The concern is therefore not that the models are guessing, but that exact cinematic tags remain unreliable enough to need scrutiny.

Allowing one neighboring category changes the picture substantially. The five highest-ranked models reach 93.8--96.8\% within-one-category agreement in their selected conditions. A model can often place an image in approximately the right part of the scale while disagreeing on the specific term. That distinction matters for use: retrieving a rough range of framing may tolerate an adjacent label, whereas checking whether a generator followed a close-up instruction may not.

The best--worst view also shows how much the chosen configuration can matter. Opus~5 spans 41.1--64.6\% exact agreement, while GPT-6 Astra spans 62.2--70.5\%. These ranges describe the configurations tested, not sampling uncertainty. Coverage must be considered alongside them: Opus~5.5's lowest-scoring condition has 90.1\% valid-answer coverage, and Gemma~4 E4B's has 61.1\%. Their low scores therefore partly reflect unanswered or unusable responses.

\subsection{The Labels Shift in Recognizable Directions}
The confusion view in Figure~\ref{fig:patterns} shows that the disagreements are unevenly distributed. Across the 24 best conditions, extreme close-ups are labeled close-up more often than they retain the extreme-close-up label. Close-ups frequently become medium close-ups, while extreme wides frequently become wides. The two ends of the scale thus often move inward by one category; they do not both collapse into a single middle label.

Medium close-up has the highest pooled exact agreement, at 74.4\%, but also receives many images assigned other reference labels. The dot distributions make this accumulation visible. Each dot keeps the color of its ShotDeck category as it moves to a predicted row. The resulting bands show how a model can capture the rough progression while redistributing images across its boundaries. This suggests that inspecting category-specific behavior is more informative than relying on one agreement score.

\subsection{A Small Score Change Can Hide a Large Relabeling}
Adding the \detailed{} instruction helps some models and hurts others. At requested effort \none{}, Qwen~125B rises from 45.2\% to 61.0\% exact agreement, while GPT-5.6 Luna falls from 50.6\% to 43.9\%. There is no single direction of improvement across the models.

More revealing is how much changes even when the score barely moves. For Qwen~3~VL~32B, agreement rises from 50.6\% to 51.2\%---six additional matches out of 990. Yet 606 predictions change. Of these, 242 become matches, 236 cease to match, and 128 change between answers that still disagree with the reference (Figure~\ref{fig:promptchanges}). Across the 23 models with \none{}, switching prompts changes 25.5--61.2\% of predictions. GPT-6 Astra is at the lower end, yet its agreement falls from 69.1\% with \simple{} to 62.6\% with \detailed{}. Opus~5.5, evaluated separately at Low, changes 21.2\% of predictions while agreement changes from 60.2\% to 60.0\%.

An aggregate score therefore does not describe whether two prompts produce interchangeable tags. For someone using the labels to organize a collection, the difference can be substantial even when an evaluation reports almost the same accuracy. The \detailed{} prompt may offer useful guidance for a particular model, but its effect needs to be checked at the level of images as well as averages.

\subsection{Reasoning and Label Order Both Matter}
Requested reasoning effort interacts with the prompt (Figure~\ref{fig:effort}). For Qwen~125B, moving from \none{} to Medium raises \simple{} agreement from 45.2\% to 58.2\%, while \detailed{} agreement changes from 61.0\% to 60.4\%. For GPT-6 Astra, \simple{} rises from 69.1\% at \none{} to 70.5\% at High, whereas \detailed{} remains between 62.2\% and 62.9\%. Opus~5 reaches its best observed score with \detailed{} at Medium. These examples show why we cannot summarize reasoning as a uniform improvement or treat definitions as a universal substitute for it.

Answer completion is also part of the result. Qwen~3.5~122B falls from 57.1\% to 50.0\% with the \detailed{} prompt when moving to Medium, while valid-answer coverage falls to 82.6\%. The local output limit can stop a reasoning response before a final label. A lower score in such a configuration therefore combines classification disagreement with failures to return an answer; it is not a clean measure of poorer visual understanding.

Reversing label order produces substantial changes without changing the available answers. With \simple{} at \none{}, 34.3\% of Qwen~3.8~27B predictions change, compared with 29.5\% for Gemma~4~31B. Their agreement moves in opposite directions: Qwen rises from 50.5\% to 56.0\%, while Gemma falls from 58.2\% to 53.3\%. The \detailed{} prompts change fewer predictions in these comparisons, but still change 12.6--21.4\% across the two effort settings and models. Additional instructions reduce this sensitivity in the tested cases; they do not remove it.

\subsection{Disagreement Also Leads Back to the Reference}
For 30 stills, none of the 24 best-condition model predictions matches ShotDeck. This does not mean the models agree with one another. Figure~\ref{fig:cases} presents generated illustrations based on three original examples chosen to make different interpretive questions visible, rather than to estimate how common each explanation is. The following interpretations and all counts concern the original stills.

In the still from \emph{The Super Mario Bros. Movie}, a large foreground character and a tiny second character offer different possible subjects for the label. In \emph{The Killer}, the foreground hand and the more distant body similarly invite different readings. In \emph{Parthenope}, the close-up reference is difficult to reconcile with the visible room and calls for review. These are our interpretations of the images, not evidence of which subject a model attended to or an adjudication of the correct label. Their value is in showing why a disagreement needs more explanation than a red mark in a confusion matrix.

\subsection{Repeated Calls Can Be Consistent Without Matching the Reference}
\begin{figure*}[t]
\includegraphics[width=\textwidth]{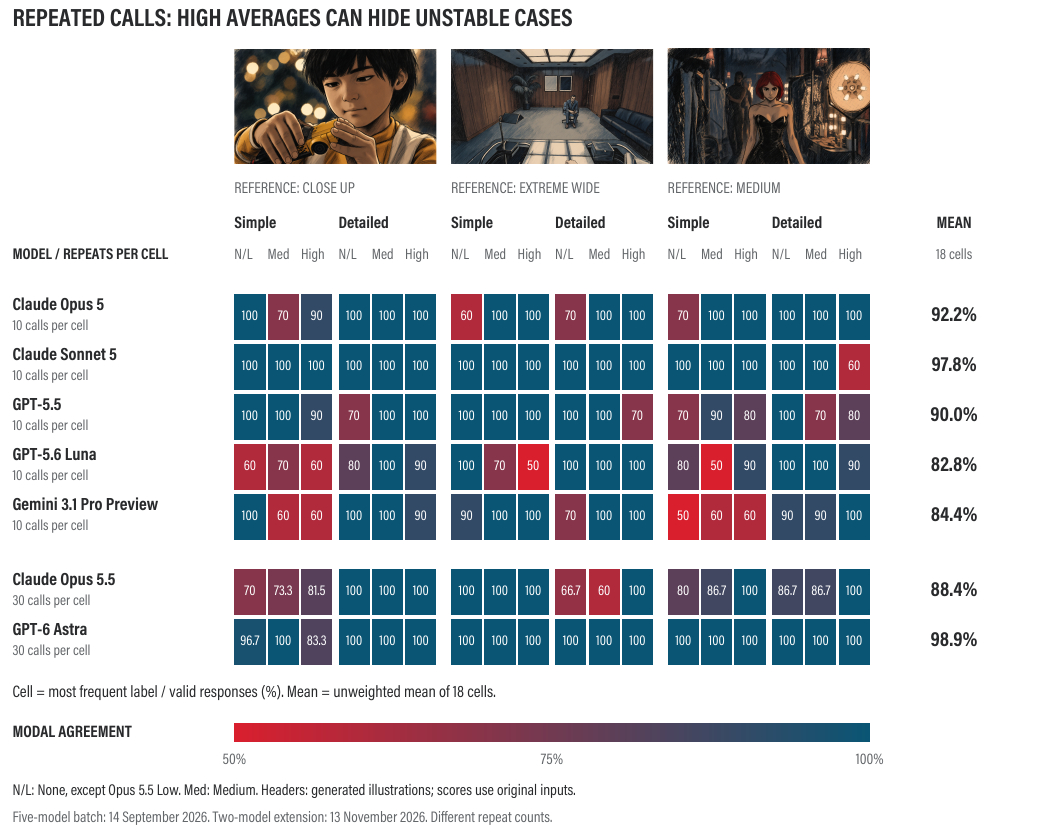}
\caption{Modal agreement for all 126 repeated-call cells. Each cell fixes the model, image, prompt, and effort; its value is the percentage of valid responses taking the most frequent label. Colours run from red at 50\% to dark blue at 100\%. The right column averages each model's 18 cells without weighting by response count. The first five models have ten calls per cell and the final two have thirty. N/L denotes None except for Opus~5.5's Low; Med denotes Medium. Values describe repeatability, not reference correctness. Header sketches are illustrative replacements; results and reference labels concern the original inputs.}
\Description{A seven-row grid has three equal-width illustrated headers: a child holding a toy car, a seated person in a large room, and a woman in a dimly lit room. Matching gutters separate the image groups and the six condition columns beneath each photo; smaller gaps separate the two three-column prompt groups. Cell values use a red-to-dark-blue scale from 50 to 100 percent. All seven model means exceed 80 percent, while 25 individual cells do not. A gap separates the original five-model batch from the two-model extension.}
\label{fig:consistency}
\end{figure*}

Figure~\ref{fig:consistency} shows every repeated-call cell, making the distinction between model means and individual configurations visible. In the original five-model batch, mean modal agreement ranges from 82.8\% (GPT-5.6 Luna) to 97.8\% (Sonnet~5). However, 21 of the 90 cells fall below 80\%, and the full cell range is 50--100\%. For example, Gemini~3.1 Pro Preview at \simple{}/\none{} splits ten responses for \texttt{9TGCJ0WZ} evenly between medium and medium wide. Thus, an average above 80\% does not imply that every model--image--prompt--effort combination meets that threshold.

In the two-model extension, Opus~5.5 averages 88.4\% modal agreement, with individual cells ranging from 60\% to 100\%; four of its 18 cells fall below 80\%. GPT-6 Astra averages 98.9\%, with cells ranging from 83.3\% to 100\%. The larger repeat count distinguishes this extension from the first batch and provides more observations of each configuration, but not a broader image sample.

Excluding absent labels answers a narrower question about the consistency of returned classifications. Counting all scheduled calls instead changes Opus~5.5's mean from 88.4\% to 86.5\% and increases its below-80\% cells from four to six. Opus~5's mean changes from 92.2\% to 91.1\%; other model means are unchanged. The valid-response denominator is therefore explicit in Figure~\ref{fig:consistency}.

Repeatability is also distinct from reference agreement. Across the two batches, 31 cells are unanimous among valid responses but disagree with the stored reference. GPT-6 Astra alone has six such cells, despite its high modal agreement. These observations show that repeatedly returning the same label does not validate that label. They do not resolve whether a disagreement is a model error, a reference problem, or a difference in interpretation.

\section{Discussion}
Our goal is to understand what it would take to use cinematic language reliably in creative tools. The results raise questions both about what a shot-size label describes and about how much a tool should rely on it. We begin with the role of the subject, then consider implications for tagging, prompt assistance, and generation. These reflections lead to our planned comparison with cinematographers and the limits of the present evaluation.

\subsection{What Does a Shot-Size Label Refer To?}
One of the most useful changes in our understanding was recognizing how much the task depends on the subject. It is tempting to approach shot size as a measurement problem: find a head, measure its size relative to the image, and assign a category. We considered this as a possible route toward a more deterministic classifier. It promises a visible reason for the label and appears easier to verify than an unrestricted language-model response.

The difficulty grows as soon as we move beyond a conventional portrait. A close-up can show a hand without a face in the image. A person may appear only as a small head near the bottom-right corner, with a largely empty background occupying the rest of the frame. If that visible head is the intended subject and the rest of the body is outside the frame, a close-up may still be a meaningful reading, despite the head occupying few pixels. These examples expose the limits of making total image occupancy the only criterion. They are conceptual cases for discussion, not additional labeled results in our evaluation.

The problem is also visible when several subjects occupy different depths. Which one determines the shot size? The large foreground character in Figure~\ref{fig:cases} supports one description, while the tiny character supports another. A model could detect both and still choose a different subject from the person who supplied the reference label. Conversely, it could return the reference label for a reason that does not reflect the intended reading. Exact agreement cannot distinguish these possibilities.

For a computer scientist or designer approaching the task through composition, the obvious quantities may be bounding boxes, occupied area, and distances from the frame's edges. Those quantities are useful, but cinematic language also directs attention to subjects and their presentation. We do not yet have a sufficient account of how cinematographers resolve these relationships in difficult stills. The subject-based approach in prior computational work \cite{rao2020unified} is relevant here, but detecting a subject and deciding which subject a description concerns remain different operations.

This also asks us to look critically at our own \detailed{} prompt. It combines visible body extent, image occupancy, and environmental context in a short set of definitions. Those cues can point in different directions. Better agreement after supplying the prompt would show that the instruction helps reproduce this reference under that condition; it would not settle the underlying definition. A productive next step is to ask cinematographers how they interpret such cases and what information they need, rather than continuing to elaborate a rubric solely from our assumptions.

\subsection{Use Labels as Suggestions That Can Be Inspected}
The results argue for care in tools that use VLM-generated cinematic tags. A label may be useful without being sufficiently reliable to act as an unquestioned description. For image search, approximate agreement could help retrieve a useful neighborhood of examples. A person looking for close framing might accept a mixture of close-ups and medium close-ups, then make their own selection. The same behavior is more problematic when the label becomes a filter that silently excludes relevant material or a metric that declares whether a creative instruction was followed.

Prompt sensitivity adds a less visible problem. In Figure~\ref{fig:promptchanges}, two configurations with almost identical aggregate agreement would organize many of the same images differently. If a system developer changes the prompt, a collection's tags could change substantially without an obvious change in the headline evaluation score. We therefore suggest retaining the prompt and model configuration alongside generated tags, checking category transitions when a configuration changes, and keeping representative stills available for inspection. These are implications of the observed behavior, rather than design recommendations validated through a user study.

Frame Analyst helped us make this inspection part of our own process. A distribution view made it possible to notice an accumulation of medium close-ups; following its marks back to images helped us ask what those labels were describing. This experience suggests a role for interfaces that reveal the examples behind an automated claim. A useful analysis tool might show alternative classifications, distinguish an unanswered request from a disagreement, or invite a person to identify the subject before reviewing the category. The interface could also preserve multiple plausible descriptions when a single label would hide a meaningful difference.

There is a limit to what uncertainty displays alone can accomplish. We did not measure calibrated confidence. The unanimous reference disagreements in the repeated-call study show why modal agreement should not automatically become a confidence score, and consistency within a fixed prompt does not imply robustness to changing that prompt. Several models can share a convention that differs from the reference, and a stable prediction can still be inappropriate. Our immediate aim is more modest: make the origin and consequences of a label visible enough that a creator or analyst can judge whether it serves their task.

\subsection{Prompt Assistance Needs to Preserve the Creative Request}
The classification findings also matter to our interest in prompt assistance. A system might ask a VLM to describe a reference image, expand a short instruction, or check a generated result. In each case, the model mediates a creator's use of cinematic language. If it changes a close-up to a medium close-up, chooses a different subject, or introduces environmental details that encourage a wider framing, the resulting prompt may read fluently while expressing a different intention.

We have not evaluated prompt-enhancement tools here, so we cannot state how frequently this happens in practice. The concern follows from the sensitivity and disagreement observed in a more constrained task: choosing one of seven provided labels. It would be premature to assume that adding richer prose around those labels makes the interpretation dependable. An expanded description should remain something a creator can inspect and revise.

This is particularly relevant to iterative workflows. Work such as Protosampling treats generation as part of developing a visual idea across successive actions \cite{guo2026protosampling}. A creator may want to preserve one aspect of an image while changing another. If the intended operation is to widen a shot, a useful tool should help establish which subject and visual relationships are being preserved, then make the proposed framing change legible. Our study does not identify the best interaction technique for doing this, but it suggests that a text box followed by automatic reinterpretation leaves an important part of the process hidden.

Our informal experience with prompting workarounds points in the same direction. Describing shoes to encourage a full-body view may produce a useful outcome, but it does not tell us whether the model has learned the requested shot-size concept or is responding to associated content. Understanding that distinction would help us design controls that people can transfer between subjects and scenes, rather than learning a separate prompting trick for each image.

\subsection{What This Tells Us About Improving Generation}
Our long-term interest is whether better grounding in cinematic language can improve generative control. Several interventions remain plausible. One could improve the captions used for training, fine-tune a VLM for cinematic description, adapt the image generator itself, or use a low-rank adapter to specialize part of the model \cite{hu2022lora}. A hybrid approach could combine visual measurements with an explicit choice of subject. Each option targets a different part of the process and needs its own evaluation.

The present results cannot choose among them. We have not inspected the training data of the evaluated models, so we cannot establish that non-expert annotation or automated captioning caused the observed disagreements. We also cannot infer that a VLM's internal text representations lack a concept because its final classification response is wrong. An image generator's output depends on more than the label a separate model would return. Keeping these distinctions explicit prevents an appealing explanation from becoming an unsupported conclusion.

There is still a concrete reason to investigate the data. If a model repeatedly applies a term differently from the intended cinematic convention, using its labels as training supervision could carry that difference into a downstream system. This is a possibility to test through controlled comparisons, not evidence of poisoned data or recursive degradation in the present models. The same caution applies to ShotDeck: replacing automated labels with reference-library tags does not remove the need to understand how those tags were assigned.

An informative follow-up would hold the generation task fixed while changing one intervention at a time, then ask cinematographers whether the requested framing was achieved. Classification agreement could be measured alongside that outcome, but should not substitute for it. An improvement in one would be evidence about their relationship only if it coincided with improvement in the other under a suitable comparison. This would bring the work back to the practical question that started it: can a creator use a familiar cinematic instruction and obtain the intended change?

\subsection{The Next Comparison Is with Cinematographers}
Our next planned step is to ask two or three cinematographers to label the same stills independently, then compare their judgments with one another, with ShotDeck, and with the model predictions. This work has not yet been completed. We expect it to help separate cases with a widely shared interpretation from cases where a single label conceals different readings.

The discussion should include what the label refers to, not only which category is selected. When cinematographers disagree, asking which subject they considered and why may be more informative than immediately resolving the difference by majority vote. Some images may have a clear annotation error; others may support several useful descriptions. Work on label variation provides a reason to retain these distinctions rather than reducing every disagreement to noise \cite{plank2022human,uma2021learning}.

We have begun preparing support for this annotation work, but do not present an annotation tool or a finalized protocol as a contribution here. The appropriate definitions, calibration, and treatment of ambiguous cases should be developed with the cinematographers. Their judgments would provide a stronger basis for deciding what to fine-tune, what to measure geometrically, and where an interface should let a creator specify the intended subject directly.

\subsection{Limitations}
This report evaluates agreement with a particular reference on a selected cohort, not cinematic understanding in general. The stills are nearly balanced across seven categories and span many productions, but they are drawn from one library and exclude multi-label entries. Related images can share visual characteristics, and a still cannot provide all the narrative or temporal information available in a complete shot. The results do not cover camera movement, angle, lens choice, or the broader meaning of ``cinematic.''

The reference is also provisional. Unknown annotation provenance limits how confidently we can interpret disagreement as a model error. Our qualitative cases were chosen after examining the results and are illustrative; they do not establish the prevalence of ambiguity, the frequency of incorrect ShotDeck labels, or the mechanisms behind a model's prediction. The same caution applies to exploratory subgroup comparisons. For example, metadata-derived human-presence flags separate groups with different agreement, but these flags are not verified visual annotations and their shot-size distributions differ markedly: 132 of 177 unflagged stills are at the two scale endpoints. This prevents attributing the difference to the absence of people.

The model comparison is a snapshot of configurations recorded from August to November~2026. Quantization, image processing, available reasoning controls, and output limits differ. Selection of the strongest condition on the evaluation cohort is optimistic, and unequal numbers of conditions give models different opportunities to achieve a high score. The broader collection was developed iteratively; it should not be read as a preregistered, fully crossed experiment. The shared cohort and preserved requests support the within-image comparisons, but do not eliminate these differences between systems.

Finally, the parser introduces its own conventions, and we have not independently validated every normalized response. Prompt reversal was tested on two models only. The repeated-call study covers only three image identifiers and two collection dates, with different repeat counts and incomplete historical image provenance. Its conditional proportions are descriptive, not population estimates; seeds are not controlled uniformly across providers. We did not conduct a controlled evaluation of generation or a user study of Frame Analyst. Those limits leave several explanations open, but do not remove the immediate observation: the labels returned for these images depend substantially on the model and on how the task is presented.

\section{Conclusion}
Cinematic vocabulary offers a compelling way to describe what we want to see. This evaluation shows why its use in automated workflows still requires care. Across 24 VLMs and 990 ShotDeck stills, exact agreement remains limited even when predictions are often close on the ordered scale. Definitions, reasoning settings, and label order can change the results, sometimes reorganizing many individual labels behind a nearly unchanged average. Repeated calls can be highly consistent, but that consistency does not guarantee reference agreement or stability under a changed instruction.

Inspecting the images also changes the question. Some disagreements invite closer attention to the subject being described and to the reference itself. We therefore see comparison with cinematographers as the next step, both to strengthen the evaluation and to understand where a single category is insufficient. For now, VLM-generated cinematic tags can support exploration and analysis, but should remain open to inspection before they are used to direct, evaluate, or train creative systems.

\bibliographystyle{ACM-Reference-Format}
\bibliography{references}

@book{bordwell2020film,
  author    = {David Bordwell and Kristin Thompson and Jeff Smith},
  title     = {Film Art: An Introduction},
  edition   = {12th},
  publisher = {McGraw-Hill Education},
  address   = {New York, NY, USA},
  year      = {2020}
}

@book{katz2019film,
  author    = {Steven D. Katz},
  title     = {Film Directing Shot by Shot: Visualizing from Concept to Screen},
  edition   = {25th Anniversary},
  publisher = {Michael Wiese Productions},
  address   = {Studio City, CA, USA},
  year      = {2019}
}

@book{mercado2022filmmaker,
  author    = {Gustavo Mercado},
  title     = {The Filmmaker's Eye: Learning (and Breaking) the Rules of Cinematic Composition},
  edition   = {2nd},
  publisher = {Focal Press / Routledge},
  address   = {New York, NY, USA},
  year      = {2022}
}

@book{bowen2018grammar,
  author    = {Christopher J. Bowen},
  title     = {Grammar of the Shot},
  edition   = {4th},
  publisher = {Focal Press / Routledge},
  address   = {New York, NY, USA},
  year      = {2018}
}

@inproceedings{huang2020movienet,
  author    = {Qingqiu Huang and Yu Xiong and Anyi Rao and Jiaze Wang and Dahua Lin},
  title     = {{MovieNet}: A Holistic Dataset for Movie Understanding},
  booktitle = {Computer Vision -- ECCV 2020},
  publisher = {Springer},
  pages     = {709--727},
  year      = {2020},
  doi       = {10.1007/978-3-030-58548-8_41}
}

@inproceedings{rao2020unified,
  author    = {Anyi Rao and Jiaze Wang and Linning Xu and Xuekun Jiang and Qingqiu Huang and Bolei Zhou and Dahua Lin},
  title     = {A Unified Framework for Shot Type Classification Based on Subject Centric Lens},
  booktitle = {Computer Vision -- ECCV 2020},
  publisher = {Springer},
  pages     = {17--34},
  year      = {2020},
  doi       = {10.1007/978-3-030-58621-8_2}
}

@article{savardi2021cinescale,
  author    = {Mattia Savardi and Andr{\'a}s B{\'a}lint Kov{\'a}cs and Alberto Signoroni and Sergio Benini},
  title     = {{CineScale}: A Dataset of Cinematic Shot Scale in Movies},
  journal   = {Data in Brief},
  volume    = {36},
  pages     = {107002},
  year      = {2021},
  doi       = {10.1016/j.dib.2021.107002}
}

@inproceedings{liu2025shotbench,
  author    = {Hongbo Liu and Jingwen He and Yi Jin and Dian Zheng and Yuhao Dong and Fan Zhang and Ziqi Huang and Yinan He and Weichao Chen and Yu Qiao and Wanli Ouyang and Shengjie Zhao and Ziwei Liu},
  title     = {{ShotBench}: Expert-Level Cinematic Understanding in Vision-Language Models},
  booktitle = {Advances in Neural Information Processing Systems (NeurIPS)},
  volume    = {38},
  pages     = {144124--144156},
  year      = {2025}
}

@article{lin2025camerabench,
  author    = {Zhiqiu Lin and Siyuan Cen and Daniel Jiang and Jay Karhade and Hewei Wang and Chancharik Mitra and Tiffany Ling and Yuhan Huang and Sifan Liu and Mingyu Chen and Rushikesh Zawar and Xue Bai and Yilun Du and Chuang Gan and Deva Ramanan},
  title     = {Towards Understanding Camera Motions in Any Video},
  journal   = {arXiv preprint arXiv:2504.15376},
  year      = {2025}
}

@article{lin2026chai,
  author    = {Zhiqiu Lin and Chancharik Mitra and Siyuan Cen and Isaac Li and Yuhan Huang and Yu Tong Tiffany Ling and Hewei Wang and Irene Pi and Shihang Zhu and Ryan Rao and George Liu and Jiaxi Li and Ruojin Li and Yili Han and Yilun Du and Deva Ramanan},
  title     = {Building a Precise Video Language with Human--{AI} Oversight},
  journal   = {arXiv preprint arXiv:2604.21718},
  year      = {2026}
}

@techreport{betker2023dalle3,
  author      = {James Betker and Gabriel Goh and Li Jing and Tim Brooks and Jianfeng Wang and Linjie Li and Long Ouyang and Juntang Zhuang and Joyce Lee and Yufei Guo and Wesam Manassra and Prafulla Dhariwal and Casey Chu and Yunxin Jiao and Aditya Ramesh},
  title       = {Improving Image Generation with Better Captions},
  institution = {OpenAI},
  year        = {2023},
  url         = {https://cdn.openai.com/papers/dall-e-3.pdf}
}

@article{wu2025qwenimage,
  author    = {Chenfei Wu and Jiahao Li and Jingren Zhou and Junyang Lin and Kaiyuan Gao and Kun Yan and Sheng-ming Yin and Shuai Bai and Xiao Xu and Yilei Chen and Yuxiang Chen and Zecheng Tang and Zekai Zhang and Zhengyi Wang and An Yang and Bowen Yu and Chen Cheng and Dayiheng Liu and Deqing Li and Hang Zhang and Hao Meng and Hu Wei and Jingyuan Ni and Kai Chen and Kuan Cao and Liang Peng and Lin Qu and Minggang Wu and Peng Wang and Shuting Yu and Tingkun Wen and Wensen Feng and Xiaoxiao Xu and Yi Wang and Yichang Zhang and Yongqiang Zhu and Yujia Wu and Yuxuan Cai and Zenan Liu},
  title     = {{Qwen-Image} Technical Report},
  journal   = {arXiv preprint arXiv:2508.02324},
  year      = {2025}
}

@inproceedings{zhang2023controlnet,
  author    = {Lvmin Zhang and Anyi Rao and Maneesh Agrawala},
  title     = {Adding Conditional Control to Text-to-Image Diffusion Models},
  booktitle = {Proceedings of the IEEE/CVF International Conference on Computer Vision (ICCV)},
  pages     = {3836--3847},
  year      = {2023},
  doi       = {10.1109/ICCV51070.2023.00355}
}

@inproceedings{hu2022lora,
  author    = {Edward J. Hu and Yelong Shen and Phillip Wallis and Zeyuan Allen-Zhu and Yuanzhi Li and Shean Wang and Lu Wang and Weizhu Chen},
  title     = {{LoRA}: Low-Rank Adaptation of Large Language Models},
  booktitle = {International Conference on Learning Representations (ICLR)},
  year      = {2022}
}

@inproceedings{he2025cameractrl,
  author    = {Hao He and Yinghao Xu and Yuwei Guo and Gordon Wetzstein and Bo Dai and Hongsheng Li and Ceyuan Yang},
  title     = {{CameraCtrl}: Enabling Camera Control for Video Diffusion Models},
  booktitle = {International Conference on Learning Representations (ICLR)},
  year      = {2025}
}

@inproceedings{plank2022human,
  author    = {Barbara Plank},
  title     = {The `{P}roblem' of Human Label Variation: On Ground Truth in Data, Modeling and Evaluation},
  booktitle = {Proceedings of the 2022 Conference on Empirical Methods in Natural Language Processing (EMNLP)},
  pages     = {10671--10682},
  year      = {2022},
  doi       = {10.18653/v1/2022.emnlp-main.731}
}

@article{uma2021learning,
  author    = {Alexandra N. Uma and Tommaso Fornaciari and Dirk Hovy and Silviu Paun and Barbara Plank and Massimo Poesio},
  title     = {Learning from Disagreement: A Survey},
  journal   = {Journal of Artificial Intelligence Research},
  volume    = {72},
  pages     = {1385--1470},
  year      = {2021},
  doi       = {10.1613/jair.1.12752}
}

@inproceedings{gordon2022jury,
  author    = {Mitchell L. Gordon and Michelle S. Lam and Joon Sung Park and Kayur Patel and Jeff Hancock and Tatsunori Hashimoto and Michael S. Bernstein},
  title     = {Jury Learning: Integrating Dissenting Voices into Machine Learning Models},
  booktitle = {Proceedings of the 2022 CHI Conference on Human Factors in Computing Systems (CHI '22)},
  publisher = {ACM},
  address   = {New York, NY, USA},
  pages     = {1--19},
  year      = {2022},
  doi       = {10.1145/3491102.3502004}
}

@inproceedings{sclar2024quantifying,
  author    = {Melanie Sclar and Yejin Choi and Yulia Tsvetkov and Alane Suhr},
  title     = {Quantifying Language Models' Sensitivity to Spurious Features in Prompt Design or: How I Learned to Start Worrying About Prompt Formatting},
  booktitle = {International Conference on Learning Representations (ICLR)},
  year      = {2024}
}

@inproceedings{pezeshkpour2024large,
  author    = {Pouya Pezeshkpour and Estevam Hruschka},
  title     = {Large Language Models Sensitivity to The Order of Options in Multiple-Choice Questions},
  booktitle = {Findings of the Association for Computational Linguistics: NAACL 2024},
  pages     = {2006--2017},
  year      = {2024},
  doi       = {10.18653/v1/2024.findings-naacl.130}
}

@inproceedings{liu2022design,
  author    = {Vivian Liu and Lydia B. Chilton},
  title     = {Design Guidelines for Prompt Engineering Text-to-Image Generative Models},
  booktitle = {Proceedings of the 2022 CHI Conference on Human Factors in Computing Systems (CHI '22)},
  publisher = {ACM},
  address   = {New York, NY, USA},
  pages     = {1--23},
  year      = {2022},
  doi       = {10.1145/3491102.3501825}
}

@inproceedings{wang2024promptcharm,
  author    = {Zhijie Wang and Yuheng Huang and Da Song and Lei Ma and Tianyi Zhang},
  title     = {{PromptCharm}: Text-to-Image Generation through Multi-Modal Prompting and Refinement},
  booktitle = {Proceedings of the CHI Conference on Human Factors in Computing Systems (CHI '24)},
  publisher = {ACM},
  address   = {New York, NY, USA},
  pages     = {1--21},
  year      = {2024},
  doi       = {10.1145/3613904.3642803}
}

@inproceedings{leong2025paratrouper,
  author    = {Joanne Leong and David Ledo and Thomas Driscoll and Tovi Grossman and George Fitzmaurice and Fraser Anderson},
  title     = {Paratrouper: Exploratory Creation of Character Cast Visuals Using Generative {AI}},
  booktitle = {Proceedings of the CHI Conference on Human Factors in Computing Systems (CHI '25)},
  publisher = {ACM},
  address   = {New York, NY, USA},
  pages     = {1--20},
  year      = {2025},
  doi       = {10.1145/3706598.3714242}
}

@inproceedings{guo2026protosampling,
  author    = {Alicia Guo and David Ledo and George Fitzmaurice and Fraser Anderson},
  title     = {Protosampling: Enabling Free-Form Convergence of Sampling and Prototyping through Canvas-Driven Visual {AI} Generation},
  booktitle = {Proceedings of the 2026 CHI Conference on Human Factors in Computing Systems (CHI '26)},
  publisher = {ACM},
  address   = {New York, NY, USA},
  pages     = {1--27},
  year      = {2026},
  doi       = {10.1145/3772318.3791884}
}

@inproceedings{ledo2025rotoscoping,
  author = {David Ledo},
  title = {Generative Rotoscoping: A First-Person Autobiographical Exploration on Generative Video-to-Video Practices},
  booktitle = {Proceedings of the 2025 ACM SIGCHI Conference on Creativity and Cognition},
  series = {C\&C '25},
  publisher = {Association for Computing Machinery},
  address = {New York, NY, USA},
  pages = {931--948},
  year = {2025},
  doi = {10.1145/3698061.3726926}
}

@misc{googleVideoPromptGuide,
  author = {{Google Cloud}},
  title = {Video Generation Prompt Guide},
  year = {2026},
  url = {https://docs.cloud.google.com/gemini-enterprise-agent-platform/models/video/video-gen-prompt-guide},
  note = {Accessed 30 November 2026}
}

@misc{runwayGen4ImagePromptGuide,
  author = {{Runway}},
  title = {{Gen-4} Image Prompting Guide},
  url = {https://help.runwayml.com/hc/en-us/articles/35694045317139-Gen-4-Image-Prompting-Guide},
  note = {Accessed 30 November 2026}
}
\end{document}